\documentclass[12pt]{article}

\usepackage[letterpaper,margin=1.25in,includefoot,footskip=17pt]{geometry}
\usepackage{setspace}
\usepackage[T1]{fontenc}
\usepackage[utf8]{inputenc}
\usepackage{lmodern}
\usepackage{microtype}
\usepackage{amsmath,amssymb,amsthm,mathtools}
\usepackage{booktabs,array,longtable}
\usepackage{graphicx}
\usepackage{caption}
\let\small\normalsize
\let\footnotesize\normalsize
\usepackage{enumitem}
\usepackage{natbib}
\bibpunct{[}{]}{,}{a}{,}{,}
\usepackage{xcolor}
\usepackage{hyperref}
\hypersetup{colorlinks=true,citecolor=black,linkcolor=black,urlcolor=blue,
hypertexnames=false,pdftitle={Faster than Autarky},
pdfauthor={Shuo Li Liu}}

\newtheorem{theorem}{Theorem}
\newtheorem{proposition}{Proposition}
\newtheorem{lemma}{Lemma}
\newtheorem{corollary}{Corollary}
\theoremstyle{definition}

\theoremstyle{remark}

\newcommand{\Pp}{\mathbb P_{+}}
\newcommand{\Pm}{\mathbb P_{-}}
\newcommand{\Ep}{\mathbb E_{+}}

\newcommand{\Err}{\operatorname{Err}}

\newcommand{\Ber}{\operatorname{Ber}}
\newcommand{\ind}{\mathbf 1}

\title{\textbf{Faster than Autarky}}
\author{Shuo Li Liu\thanks{\protect\onehalfspacing
Email: \href{mailto:shuoliliu@princeton.edu}{shuoliliu@princeton.edu}.
The author reports no external funding or conflicts of interest.
This study uses no external or human-subject data.
LLM is used for research assistance, reference-search, fact-check, lean4 verification, langauge polishing, and formatting.}\\[0.4em]
{\normalsize Department of Economics, Princeton University}}
\date{November 6, 2026}

\begin{document}

\maketitle
\thispagestyle{plain}

\begin{abstract}
Can every member of a connected network learn faster in equilibrium than an
isolated agent? Huang, Strack, and Tamuz (2024) and Brandl (2026) left this
question open. Two investors suffice. In every finite group of at least two,
observing one another's past decisions lets every investor beat autarky in
every sequential equilibrium. This holds for any common finite signal
experiment with distinct full-support laws in the two states, even when false
positives and false negatives are unequally likely. For symmetric binary
signals, we obtain the exact rate for every
group size: complete observation attains it for everyone, and no network
can improve it for everyone. The rate equals the exponent of a persistent
wrong consensus, is independent of patience, and approaches the information
ceiling as the population grows.
\end{abstract}


\clearpage

\section{Introduction}
\label{sec:introduction}

If two investors shared their independent private signals, each could learn
at twice the exponential rate available to either alone. Observing two
decisions is different: when one investor follows the other's lead, what
looks like independent confirmation may reflect the same signal. Can observing actions nevertheless make every investor learn faster
in equilibrium than in isolation? \citet[p.~17]{HuangStrackTamuz2024} left
this question open for connected networks. \citet[Remark~5]{Brandl2026}
showed that prescribed strategies can deliver a gain in large networks and
asked whether equilibrium can do the same (\href{https://arxiv.org/pdf/2504.12136v2\#page=18}{Remark~3 in the 2025 preprint}).

We answer yes. The strict gain holds for any common informative finite
signal experiment with full support (Appendix~\ref{app:asymmetric}, Theorem~\ref{thm:asymmetric}). For symmetric binary
signals we determine the exact gain. Each period, investors receive private signals about a fixed
fundamental and choose long or short positions. They observe their
neighbors' past positions; their own choices can influence what those
neighbors reveal later. Even two investors who observe each other learn
strictly faster than either would in autarky. For any group of two or more
and any discount factor in $(0,1)$, the symmetric binary model gives every
investor the same exponential rate of error decay in every sequential
equilibrium under complete observation. No network can deliver a higher rate to its slowest learner.

Let $p>1/2$ denote signal precision, write
\[
 \ell=\log\frac{p}{1-p},\qquad
 I_p(x)=D_{\mathrm{Ber}}
 \left(\frac{1+x/\ell}{2}\middle\|p\right),
\]
and, for $n\ge2$, let $\beta_n\in(0,(2p-1)\ell)$ solve
\begin{equation}
 \beta_n=(n-1)I_p(\beta_n).
 \label{eq:intro_fixed_point}
\end{equation}
The equilibrium frontier is
\begin{equation}
 \boxed{R_n=\Gamma_n:=\frac{n\beta_n}{n-1}=nI_p(\beta_n).}
 \label{eq:intro_main}
\end{equation}
For every $n\ge2$, $\Gamma_n$ exceeds the autarky exponent
$C_p=-\log(2\sqrt{p(1-p)})$. At signal precision $p=0.70$, for example,
the exponent rises from $0.0872$ in isolation to $0.1196$ for two mutually
observing investors and $0.1658$ for five under complete observation
(Table~\ref{tab:numerical_rates}).

The fixed point in \eqref{eq:intro_fixed_point} comes from
\citet{HarelEtAl2021}, who derived $\Gamma_n$ for one way a myopic group
can go wrong: everyone chooses the same incorrect action for a long time.
That event bounds the speed of learning from above. To establish equality,
we must show that other histories, including switches and disagreements,
never leave an investor wrong at a lower exponential cost. We prove this
for every complete-network equilibrium, including those in which investors
choose positions strategically. A separate upper bound shows that no other
network can improve on this rate for everyone.

\citet{HuangStrackTamuz2024} bound equilibrium learning rates independently
of population size. \citet{Brandl2026} identifies the information ceiling
and shows that a planner can approach it. In our binary model the exact
finite-population rates approach that same ceiling in equilibrium:
\begin{equation}
 \Gamma_n\longrightarrow
 \mu_p=(2p-1)\log\frac{p}{1-p}
 =D\!\left(\Ber(p)\middle\|\Ber(1-p)\right).
 \label{eq:intro_limit}
\end{equation}
The frontier approaches the known information ceiling but remains bounded,
whereas direct signal pooling gives exponent $nC_p$.

Persistent rational groupthink determines the finite-population rate.
During a wrong consensus, each investor interprets the others' continued
agreement as evidence for the wrong state. Continuing the wrong position
requires her private likelihood path to remain below an endogenous linear
boundary. The fixed point equates that boundary's slope to the evidence
generated by the other $n-1$ investors. Corollary
\ref{cor:persistent_consensus} shows that every eventually unanimous
transcript with positive probability in the matching state has
opposite-state prefix exponent $\Gamma_n$. Disagreement and switching
histories cannot leave an investor wrong at a lower exponential cost.

Forward-looking behavior complicates this exactness claim: additional
links change incentives as well as information, and eventual myopic
behavior does not control the rare histories that determine an exponent.
Sequential rationality confines strategic departures from the
posterior-modal action to a fixed likelihood band. Patience affects its
width, which vanishes after normalization by time.

On the complete network, independent private randomization makes each
public transcript cell a product of private events. R\'enyi changes of
measure aggregate the cells without an exponential union-bound loss;
a switching lemma excludes cheaper disagreement paths. On an arbitrary
network, a rate above $\Gamma_n$ would give summable errors and positive
probability to an eventually correct infinite transcript. Factorization,
posterior optimality, and a change of measure along that transcript imply
the same fixed-point bound.

Unlike sequential cascade models
\citep{Banerjee1992,BikhchandaniHirshleiferWelch1992,Welch1992}, investors
here act repeatedly and receive fresh signals. Related work studies how
networks shape learning \citep{AcemogluEtAl2011,MosselSlyTamuz2015,
RosenbergVieille2019}. We determine the sharp equilibrium rate in the
specified binary model; optimality of the complete network does not imply
that every additional link improves learning.

Section \ref{sec:model} defines the model, and Section \ref{sec:results}
states the results. Sections \ref{sec:complete} and \ref{sec:cap} prove
attainment and the universal bound. Section \ref{sec:implications}
discusses scope. The appendix supplies the large-deviation, switching,
and equilibrium-existence arguments.

\section{Investment Decisions and Information}
\label{sec:model}

\subsection{Fundamental, private research, and positions}

There are $n$ long-lived investors, indexed by $i\in N=\{1,\ldots,n\}$.
They share a prior over a fixed fundamental $\theta\in\{-1,+1\}$:
$\Pr(\theta=+1)=\Pr(\theta=-1)=1/2$.  We call $+1$ the high state and
$-1$ the low state.

At every date $t=1,2,\ldots$, investor $i$ receives a private research signal
$s_{i,t}\in\{-1,+1\}$.  Conditional on the fundamental, signals are
independent across investors and dates, and

\begin{equation}
 \Pr(s_{i,t}=\theta\mid\theta)=p,
 \qquad p\in(1/2,1).
 \label{eq:signal_law}
\end{equation}

Investor $i$ then chooses a position direction $a_{i,t}\in\{-1,+1\}$,
where $+1$ denotes a unit long position and $-1$ a unit short position.
The payoff at that date is

\begin{equation}
 u_i(a_{i,t},\theta)=\ind\{a_{i,t}=\theta\}.
 \label{eq:flow_payoff}
\end{equation}

The payoff scores directional accuracy; it has no price or market-clearing
interpretation. It provides no observed feedback during play.

Investors discount future payoffs by $\delta\in(0,1)$.  Their normalized
objective is

\begin{equation}
 (1-\delta)\,
 \mathbb E\!\left[\sum_{t\ge1}\delta^{t-1}
   \ind\{a_{i,t}=\theta\}\right].
 \label{eq:discounted_payoff}
\end{equation}

The normalization puts continuation values in $[0,1]$.

\subsection{Disclosure network and timing}

A fixed directed graph $G=(N,E)$ determines who observes whose positions.  We write
$j\to i$ when investor $i$ observes investor $j$.  At date $t$, investor $i$
knows exactly her private signals $s_i^t=(s_{i,1},\ldots,s_{i,t})$, her own
past positions, and the positions of every in-neighbor through date $t-1$.
In particular, she does not observe another investor's signals, posterior,
or randomization, and no investor observes realized payoffs, including her
own, during play.
Investors choose all date-$t$ positions simultaneously.
Designated observers see those positions before date $t+1$.

The complete disclosure network contains both directed edges between every
pair of distinct investors. A graph is strongly connected if every investor
can reach every other along a directed path.

Let $h_{i,t}$ denote investor $i$'s information before her date-$t$ action.
A behavioral strategy $\sigma_i$ assigns a probability distribution on
$\{-1,+1\}$ to each finite information history.  Strategies may use the
entire available history and private randomization.  They need not be
stationary, Markov, or monotone, and tie-breaking need not be deterministic.

\subsection{Equilibrium}

An assessment consists of a strategy profile and beliefs at every finite
information set. We use sequential equilibrium \citep{KrepsWilson1982}
for the discounted infinite-horizon game. Sequential rationality holds at
every finite information set. Consistency requires a coordinatewise limit
of one sequence of globally completely mixed behavioral profiles and their
Bayes beliefs; off-path beliefs cannot be selected separately at each
history.

A sequential equilibrium exists on every finite graph. Appendix
\ref{app:existence} extracts a diagonal assessment from finite-horizon
equilibria; the discounted tail bound preserves sequential rationality.

\subsection{Learning rates}

For equilibrium $\sigma$, investor $i$'s date-$t$ ex ante position error is

\begin{equation}
 \Err_{i,t}(\sigma)
 =\Pr_\sigma(a_{i,t}\ne\theta)
 =\frac12\Pp(a_{i,t}=-1)+\frac12\Pm(a_{i,t}=+1).
 \label{eq:error_def}
\end{equation}

Her learning rate is the lower exponential rate

\begin{equation}
 r_i(\sigma)
 =\liminf_{t\to\infty}-\frac1t\log \Err_{i,t}(\sigma).
 \label{eq:rate_def}
\end{equation}

The liminf requires sustained accuracy: error bounded away from zero at
arbitrarily late dates gives rate zero, even if those dates have zero
density.

For a fixed population, define the equilibrium disclosure frontier

\begin{equation}
 R_n(p,\delta)
 =\sup_{G,\sigma}\min_{i\in N}r_i(\sigma),
 \label{eq:Rn_def}
\end{equation}

where the supremum is over strongly connected directed graphs on $n$
investors and sequential equilibria on those graphs.  The large-population
frontier is

\begin{equation}
 R_\infty(p,\delta)=\limsup_{n\to\infty}R_n(p,\delta).
 \label{eq:Rinf_def}
\end{equation}

The minimum in \eqref{eq:Rn_def} excludes gains achieved by sacrificing
one investor's learning.

\subsection{Likelihood notation and benchmarks}

Write $q=1-p$ and

\begin{equation}
 \ell=\log\frac pq,
 \qquad
 R_{i,t}=\ell\sum_{u=1}^t s_{i,u},
 \qquad
 \mu=(2p-1)\ell.
 \label{eq:raw_llr}
\end{equation}

The quantity $R_{i,t}$ is the log likelihood ratio of investor $i$'s raw
signals in favor of the high state; $\mu$ is its drift under that state.  For
$x\in[-\mu,\mu]$, define

\begin{equation}
 I_p(x)=D_{\mathrm{Ber}}
 \left(\frac{1+x/\ell}{2}\middle\|p\right).
 \label{eq:I_def}
\end{equation}

The binary likelihood identity

\begin{equation}
 I_p(-x)=x+I_p(x)
 \label{eq:binary_identity}
\end{equation}

links the large-deviation cost of a correct-signal deviation to the cost of
persistent wrong consensus.

An isolated investor chooses the posterior-modal position.  Her error is
given by the binomial tail at one half, with exponent

\begin{equation}
 C_p=I_p(0)=-\log\bigl(2\sqrt{pq}\bigr).
 \label{eq:autarky_rate}
\end{equation}

If all $n$ current signals were directly pooled each date, the corresponding
benchmark would be $nC_p$.  This pooling benchmark is infeasible in the
model, where investors observe only lagged position directions chosen for
payoff.

\section{The Equilibrium Learning Frontier}
\label{sec:results}

For $n\ge2$, let $\beta_n$ be the unique solution in $(0,\mu)$ to

\begin{equation}
 (n-1)I_p(\beta_n)=\beta_n,
 \label{eq:beta_def}
\end{equation}

and define

\begin{equation}
 \Gamma_n=nI_p(\beta_n)
 =\frac{n\beta_n}{n-1}
 =\beta_n+I_p(\beta_n).
 \label{eq:gamma_def}
\end{equation}

Existence and uniqueness follow because $I_p$ is continuous and strictly
decreasing on $[0,\mu]$, with $I_p(0)=C_p>0$ and $I_p(\mu)=0$.

\begin{theorem}[Equilibrium learning frontier]
\label{thm:main}
For every $p\in(1/2,1)$, $\delta\in(0,1)$, and $n\ge2$,

\begin{equation}
 R_n(p,\delta)=\Gamma_n(p).
 \label{eq:main_theorem}
\end{equation}

Every sequential equilibrium on the complete disclosure network gives every
investor the exact learning rate $\Gamma_n$.  No sequential equilibrium on
any $n$-investor disclosure network can give all investors a strictly higher
rate.  For one investor,

\begin{equation}
 R_1(p,\delta)=C_p=-\log\bigl(2\sqrt{p(1-p)}\bigr),
 \label{eq:n1_value}
\end{equation}

and

\begin{equation}
 R_\infty(p,\delta)
 =(2p-1)\log\frac{p}{1-p}=\mu.
 \label{eq:large_n_value}
\end{equation}
\end{theorem}

\subsection{Population size, efficiency, and patience}

\begin{proposition}[Properties of the frontier]
\label{prop:properties}
For fixed $p\in(1/2,1)$:

\begin{enumerate}[label=(\roman*)]
\item $C_p<\Gamma_n<\mu$ for every $n\ge2$;
\item $\Gamma_n$ is strictly increasing in $n$ and converges to $\mu$;
\item if $v=4p(1-p)\ell^2$, then
\begin{equation}
 \Gamma_n
 =\mu-\sqrt{\frac{2v\mu}{n}}+O(n^{-1});
 \label{eq:large_n_expansion}
\end{equation}
\item the direct-pooling efficiency ratio satisfies
\begin{equation}
 \frac{\Gamma_n}{nC_p}\longrightarrow0.
 \label{eq:efficiency_ratio}
\end{equation}
\end{enumerate}
\end{proposition}

To see the first two claims, define $g(x)=x+I_p(x)$.  On $[0,\mu]$, $g$ is
strictly increasing, $g(0)=C_p$, and $g(\mu)=\mu$; display
\eqref{eq:IA_rate_derivatives} in Appendix \ref{app:rate_details} records the
derivatives of $I_p$ behind these facts.
The root $\beta_n$ lies in $(0,\mu)$, so
$C_p=g(0)<g(\beta_n)=\Gamma_n<g(\mu)=\mu$.  Increasing $n$ shifts
$(n-1)I_p(x)-x$ upward on $[0,\mu)$ and therefore raises its unique root, so
$\beta_n$ is strictly increasing in $n$; because $g$ is strictly increasing,
$\Gamma_n=g(\beta_n)$ is strictly increasing in $n$ as well.  The roots
converge to $\mu$ because $I_p(\beta_n)=\beta_n/(n-1)\to0$ while $I_p$ is
continuous and strictly decreasing with $I_p(\mu)=0$; hence
$\Gamma_n=g(\beta_n)\to g(\mu)=\mu$.  A quadratic expansion

\[
 I_p(\mu-y)=\frac{y^2}{2v}+O(y^3),
\]

which follows from $I_p(\mu)=I_p'(\mu)=0$ and $I_p''(\mu)=1/v$, gives
\eqref{eq:large_n_expansion}.  The last claim follows because the numerator
is bounded while the direct-pooling benchmark grows linearly.

\begin{table}[htbp]
\onehalfspacing
\centering
\caption{Equilibrium error exponents}
\label{tab:numerical_rates}
\begin{tabular}{c@{\hspace{1.4em}}ccccc}
\toprule
Signal precision & Autarky $C_p$ & $\Gamma_2$ & $\Gamma_5$ & $\Gamma_{20}$ & Limit $\mu$ \\
\midrule
0.60 & 0.0204 & 0.0280 & 0.0389 & 0.0544 & 0.0811 \\
0.70 & 0.0872 & 0.1196 & 0.1658 & 0.2302 & 0.3389 \\
0.80 & 0.2231 & 0.3056 & 0.4218 & 0.5794 & 0.8318 \\
0.90 & 0.5108 & 0.6980 & 0.9541 & 1.2837 & 1.7578 \\
\bottomrule
\end{tabular}
\begin{minipage}{0.90\textwidth}
\vspace{0.4em}\footnotesize\textit{Notes:} The table reports the isolated-research rate, the exact equilibrium frontier for selected population sizes, and its large-population limit. All logarithms are natural.
\end{minipage}
\end{table}

Table \ref{tab:numerical_rates} illustrates the gain over autarky and the
gap to $\mu$, which closes at order $n^{-1/2}$. The frontier is independent
of $\delta$: sequential rationality confines strategic departures from
the posterior-modal action to a fixed likelihood band
(Lemma \ref{lem:posterior_band}). Patience changes its width and may
affect finite-time errors, but the band vanishes after division by time.

\section{Why Complete Transparency Attains the Frontier}
\label{sec:complete}

Every sequential equilibrium on the complete disclosure network gives every
investor a rate of at least $\Gamma_n$.  We prove this without characterizing
equilibrium strategies.  The argument uses the posterior support restriction
from sequential rationality, the rectangular structure of public transcript
cells, and likelihood bounds that hold uniformly over all switching histories.

\subsection{Sequential rationality confines experimentation}

Let $L_{i,t}$ be investor $i$'s posterior log likelihood ratio in favor of the
high state at an information set, and let

\begin{equation}
 K_\delta=-\log(1-\delta).
 \label{eq:Kdelta}
\end{equation}

\begin{lemma}[Posterior support band]
\label{lem:posterior_band}
At every information set in a sequential equilibrium, every action in the
support of investor $i$'s strategy satisfies

\begin{equation}
 a_{i,t}=-1\Rightarrow L_{i,t}\le K_\delta,
 \qquad
 a_{i,t}=+1\Rightarrow L_{i,t}\ge-K_\delta.
 \label{eq:posterior_band}
\end{equation}
\end{lemma}

\begin{proof}
Suppose the posterior-modal state has probability $1-e>1/2$.  An investor who
plays that state forever secures a normalized continuation value of $1-e$.
If she plays the nonmodal action now, even the maximal payoff at every later
date gives a value of at most $(1-\delta)e+\delta$.  Thus a nonmodal action
can belong to the support only if

\[
 1-e\le(1-\delta)e+\delta,
\]

or $(1-e)/e\le1/(1-\delta)$, which gives
\eqref{eq:posterior_band}.  A posterior-modal action always satisfies the
corresponding inequality.
\end{proof}

The bound applies at on- and off-path information sets, including when
investors use behavioral mixing.  It allows nonmyopic behavior: the state
opposite a supported action can have a likelihood advantage, but that
advantage cannot exceed the constant $K_\delta$.

\subsection{Public transcripts as private rectangles}

On the complete network, everyone observes the lagged action profile.
Represent each behavioral randomization by an independent, state-neutral
private seed.  For a public action transcript $h^s$ through date $s$, let
$C_i^s(h)$ be the set of investor $i$'s signal and seed prefixes that produce her
prescribed action path when her strategy receives the other prescribed paths
in $h^s$.  Investors observe one another's actions, not their primitives, so

\begin{equation}
 \{H^s=h^s\}=\prod_{i=1}^n C_i^s(h).
 \label{eq:rectangle}
\end{equation}

Write

\begin{equation}
 x_i=\Pp(C_i^s),\quad y_i=\Pm(C_i^s),\quad
 B_i^s=\log\frac{x_i}{y_i},\quad
 p_h=\prod_i x_i,\quad q_h=\prod_i y_i.
 \label{eq:fiber_masses}
\end{equation}

Here $p_h$ and $q_h$ are the probabilities of the public transcript in the two
states, with $\sum_iB_i^s=\log(p_h/q_h)$.

For $\lambda\in[0,1]$, define the tilted mass of a private fiber by

\begin{equation}
 A_i^\lambda(C)=\int_C d\Pp^{\,1-\lambda}d\Pm^{\,\lambda},
 \qquad
 A_h^\lambda=\prod_i A_i^\lambda(C_i^s).
 \label{eq:tilted_mass}
\end{equation}

Let

\begin{equation}
 M(\lambda)=p^{1-\lambda}q^\lambda
             +q^{1-\lambda}p^\lambda,
 \qquad c(\lambda)=-\log M(\lambda).
 \label{eq:chernoff_c}
\end{equation}

The transcript rectangles partition the primitive space.  Conditional on the
state, the primitives are independent across investors and dates, and the
seeds have the same law in both states.  Hence

\begin{equation}
 \sum_{h^s}A_h^\lambda=M(\lambda)^{ns}
 =e^{-nc(\lambda)s}.
 \label{eq:tilted_partition}
\end{equation}

The identity sums all exponentially many public histories with their exact
Renyi weights, avoiding the loss from an unweighted union bound.

Define public overlap and public Bayes risk by

\begin{equation}
 O_s=\sum_{h^s}\min\{p_h,q_h\},
 \qquad B_s^{\mathrm{pub}}=\frac12O_s.
 \label{eq:public_overlap}
\end{equation}

Refining a transcript can only reduce overlap.  For any prefix $h^s$ and any
set $\mathcal D_t(h)$ of its date-$t$ descendants,

\begin{equation}
 \sum_{g\in\mathcal D_t(h)}\min\{p_g,q_g\}
 \le\min\{p_h,q_h\}.
 \label{eq:overlap_monotone}
\end{equation}

\subsection{Regular refinements}

Fix a terminal date $t$ and $\eta>0$.  Along a positive-probability public
transcript, put

\[
 d_i^s=B_i^s-B_i^{s-1}.
\]

A date-$s$ node is regular at scale $t$ when

\begin{equation}
 \max_i|d_i^s|\le\eta t.
 \label{eq:regular_node}
\end{equation}

Let $\mathcal R_s^a(t,\eta)$ be the set of regular date-$s$ nodes whose
current action profile is $a\in\{-1,+1\}^n$, and set

\begin{equation}
 H_t=K_\delta+(n-1)\eta t.
 \label{eq:Ht}
\end{equation}

At decision date $s$, investor $i$ has posterior log likelihood

\begin{equation}
 R_{i,s}+\sum_{j\ne i}B_j^{s-1}.
 \label{eq:complete_posterior}
\end{equation}

The public parent contributes $\sum_jB_j^{s-1}$ to log likelihood.
Conditioning also on investor $i$'s exact private primitive replaces her own
fiber likelihood $B_i^{s-1}$ with the raw likelihood $R_{i,s}$.  At a regular
child, replacing the other investors' parent likelihoods with their child
values changes the sum by at most $(n-1)\eta t$.  Lemma
\ref{lem:posterior_band} then gives the following bounds, pointwise on
investor $i$'s child fiber:

\begin{align}
 a_i=-1&\Rightarrow
 R_{i,s}\le H_t-\sum_{j\ne i}B_j^s,
 \label{eq:minus_private_bound}\\
 a_i=+1&\Rightarrow
 R_{i,s}\ge-H_t-\sum_{j\ne i}B_j^s.
 \label{eq:plus_private_bound}
\end{align}

A change of measure within each fiber gives

\begin{align}
 a_i=-1&\Rightarrow
 x_i\le e^{\lambda(H_t-\sum_{j\ne i}B_j^s)}A_i^\lambda,
 \label{eq:minus_renyi}\\
 a_i=+1&\Rightarrow
 y_i\le e^{(1-\lambda)(H_t+\sum_{j\ne i}B_j^s)}A_i^\lambda.
 \label{eq:plus_renyi}
\end{align}

For a unanimous minus profile, multiplying \eqref{eq:minus_renyi} across
investors gives

\begin{equation}
 p_h^{1+(n-1)\lambda}
 \le e^{n\lambda H_t}A_h^\lambda
 q_h^{(n-1)\lambda}.
 \label{eq:unanimous_node}
\end{equation}

H\"older's inequality and \eqref{eq:tilted_partition} imply

\begin{equation}
 \sum_{h\in\mathcal R_s^{(-,\ldots,-)}(t,\eta)}p_h
 \le
 \exp\left\{
 \frac{n\lambda H_t-nc(\lambda)s}{1+(n-1)\lambda}
 \right\}.
 \label{eq:unanimous_regular_sum}
\end{equation}

Reflecting the state and action signs gives the same bound on the state-minus
mass of regular unanimous plus nodes.  Optimizing the exponent at zero
$\eta$ gives

\begin{equation}
 \sup_{\lambda\in[0,1]}
 \frac{nc(\lambda)}{1+(n-1)\lambda}=\Gamma_n.
 \label{eq:renyi_gamma}
\end{equation}

For \eqref{eq:renyi_gamma}, note that the objective vanishes at $\lambda=0$
and $\lambda=1$ and is positive in between, so its supremum is attained at an
interior point; Appendix \ref{app:mixed_gap} shows that the first-order
condition has a unique root $\lambda_*\in(0,1/2)$.  Write
$\beta=c'(\lambda_*)\in(0,\mu)$.  Cramer's dual relation \eqref{eq:IA_dual},
whose supremum is attained at $\lambda_*$ (Appendix \ref{app:mixed_gap}),
gives $c(\lambda_*)=I_p(\beta)+\lambda_*\beta$.  The first-order condition becomes
$\beta=(n-1)I_p(\beta)$, so $\beta=\beta_n$ and the objective equals
$n\beta_n/(n-1)=\Gamma_n$.

Mixed current action profiles have a larger exponential cost.  Suppose $m$
investors choose minus and $r=n-m$ choose plus.  Choose

\begin{equation}
 \lambda\in\left[\frac{r-1}{n-1},\frac r{n-1}\right],
 \quad
 \alpha=r-(n-1)\lambda,
 \quad
 k=\lambda m+(1-\lambda)r.
 \label{eq:mixed_parameters}
\end{equation}

Multiply the inequalities in
\eqref{eq:minus_renyi}--\eqref{eq:plus_renyi} corresponding to those choices.
The social-likelihood terms cancel to give

\begin{equation}
 p_h^{1-\alpha}q_h^\alpha
 \le e^{kH_t}A_h^\lambda.
 \label{eq:mixed_node}
\end{equation}

Since $\alpha\in[0,1]$, a sum restricted to regular nodes with that profile
gives

\begin{equation}
 \sum_{h\in\mathcal R_s^a(t,\eta)}\min\{p_h,q_h\}
 \le e^{kH_t-nc(\lambda)s}.
 \label{eq:mixed_regular_sum}
\end{equation}

This bound has a rate strictly above $\Gamma_n$.  For $n=2$, choose
$\lambda=1/2$ to obtain the rate $2c(1/2)=2C_p>\Gamma_2$.  For $n\ge3$,
choose the point of the interval \eqref{eq:mixed_parameters} closest to
$1/2$, which is $1/(n-1)$, its reflection $1-1/(n-1)$, or a point still
closer to $1/2$.  Since $c$ is symmetric about $1/2$ and increasing on
$[0,1/2]$, both cases give, for every $n\ge2$ and every nonunanimous
profile, the uniform rate

\begin{equation}
 \rho_n^{\mathrm{mix}}
 =nc\!\left(\min\Bigl\{\frac12,\frac1{n-1}\Bigr\}\right)>\Gamma_n,
 \label{eq:mixed_gap}
\end{equation}

so that $\rho_2^{\mathrm{mix}}=2C_p$ and
$\rho_n^{\mathrm{mix}}=nc(1/(n-1))$ for $n\ge3$.  We prove the strict
inequality in Appendix \ref{app:mixed_gap}.

\subsection{The switching lemma}

Large likelihood refinements can occur outside the regular-node sets.  We
handle a large release of information near the terminal date by scanning
backward over a fixed number of dates.

Write $U_i^s=-\log x_i^s$ and $W_i^s=-\log y_i^s$.  Private fibers are nested,
so both negative log masses have nonnegative one-period increments, and

\begin{equation}
 |d_i^s|\le\Delta U_i^s+\Delta W_i^s.
 \label{eq:variation_cost}
\end{equation}

Choose an integer $L$ satisfying

\begin{equation}
 \frac{L\eta}{2}-n\log2>\Gamma_n+1.
 \label{eq:L_choice}
\end{equation}

If every transition in the terminal $L$-date suffix is singular,
\eqref{eq:variation_cost} gives $U^t+W^t>L\eta t$, where
$U^t=\sum_iU_i^t$ and $W^t=\sum_iW_i^t$.  The overlap of each such terminal
cell is at most $e^{-L\eta t/2}$.  There are at most $2^{nt}$ transcripts, so
these cells together have overlap at most $e^{-(\Gamma_n+1)t}$.

Every other terminal transcript has a regular ancestor at some
$s\in\{t-L+1,\ldots,t\}$.  By \eqref{eq:overlap_monotone}, we can bound the
overlap of all terminal descendants by that of their prefix.  Summing the
regular-node bounds over the $L$ dates and $2^n$ current action profiles
yields constants $A_n,A_n'<\infty$ such that

\begin{align}
 O_t
 &\le L2^n e^{-\Gamma_nt+A_n\eta t+O_{\eta,n,p}(1)}
 \nonumber\\
 &\quad+L2^n e^{-\rho_n^{\mathrm{mix}}t+A_n'\eta t
 +O_{\eta,n,p}(1)}
 +e^{-(\Gamma_n+1)t}.
 \label{eq:switching_bound}
\end{align}

Take $t\to\infty$ first, then $\eta\downarrow0$.  The factors $L2^n$ and the
posterior band remain fixed as time grows, while the distance between $s$ and
$t$ stays bounded by the fixed suffix length.  None affects the exponent.
Together with the strict mixed-profile gap, this proves the next proposition.

\begin{proposition}[Complete-network public learning]
\label{prop:public_lower}
Let $n\ge2$, and consider the complete disclosure network.  For any
behavioral strategy profile whose Bayes posteriors satisfy the support band
\eqref{eq:posterior_band}, with some finite constant $K$ in place of
$K_\delta$, at every information set of positive probability,

\begin{equation}
 \liminf_{t\to\infty}-\frac1t\log B_t^{\mathrm{pub}}
 \ge\Gamma_n.
 \label{eq:public_rate_lower}
\end{equation}
\end{proposition}

The proof above uses the complete network through the posterior formula
\eqref{eq:complete_posterior}, which requires every investor to observe the
whole transcript, so that the transcript rectangle \eqref{eq:rectangle} is
her own information event; it uses $n\ge2$ through the definition of
$\Gamma_n$; and it uses the band only to derive
\eqref{eq:minus_private_bound}--\eqref{eq:plus_private_bound}, at investors'
positive-probability decision information sets whose public parent is a
positive-probability transcript, with $K$ in place of $K_\delta$ in
\eqref{eq:Ht}.  Every sequential equilibrium satisfies the hypothesis with
$K=K_\delta$ by Lemma \ref{lem:posterior_band}.

The switching lemma extends the persistent-consensus calculation to the
entire error event.  The bound includes arbitrary aperiodic action changes
and large likelihood releases, even with private randomization and
history-dependent strategies.

\subsection{From public learning to every investor}

Public Bayes risk and each investor's position error have the same rate.
Fix a public parent $h^{t-1}$ and integrate \eqref{eq:posterior_band} over the
private types who choose minus:

\[
 \Pp(a_{i,t}=-,h^{t-1})
 \le e^{K_\delta}\Pm(a_{i,t}=-,h^{t-1}).
\]

The left side is at most $\Pp(h^{t-1})$.  Summing over parents and applying
the symmetric argument, we obtain

\begin{equation}
 B_t^{\mathrm{pub}}\le\Err_{i,t}
 \le2e^{K_\delta}B_{t-1}^{\mathrm{pub}}.
 \label{eq:public_action_sandwich}
\end{equation}

For the first inequality, after seeing date-$t$ positions, a public observer
can imitate investor $i$.  Neither a fixed factor nor a one-date shift
changes a liminf exponent.  Combining Proposition \ref{prop:public_lower}
with \eqref{eq:public_action_sandwich} gives

\begin{equation}
 r_i(\sigma)\ge\Gamma_n
 \quad\text{for every investor in every complete-network sequential equilibrium.}
 \label{eq:complete_lower}
\end{equation}

\section{Why No Disclosure Network Can Do Better}
\label{sec:cap}

The reverse inequality holds on every directed network, whether or not it is
complete or strongly connected.  Suppose all $n$ investors learn faster than
$\Gamma_n$.  We show that this would require likelihood slopes that violate
the fixed point \eqref{eq:beta_def}.

\begin{proposition}[Universal finite-population bound]
\label{prop:universal_cap}
For every $n\ge2$, every $n$-investor observation graph, and every
sequential equilibrium $\sigma$ on it,

\begin{equation}
 \min_i r_i(\sigma)\le\Gamma_n.
 \label{eq:universal_cap}
\end{equation}
\end{proposition}

\subsection{A positive-probability correct transcript}

Suppose, to the contrary, that $r_*:=\min_i r_i>\Gamma_n$.  Because
$\Gamma_n<\mu$, we can choose

\begin{equation}
 \Gamma_n<\rho<\rho'<\min\{r_*,\mu\}.
 \label{eq:rho_choice}
\end{equation}

By the definition of the liminf, every investor satisfies, for all
sufficiently large $t$,

\begin{equation}
 \Err_{i,t}\le e^{-\rho't}.
 \label{eq:summable_errors}
\end{equation}

Under the high state, the probabilities of minus positions are summable.
By Borel--Cantelli, all investors eventually choose plus almost surely.  The
set of eventually-all-plus action sequences is countable, since a finite
date and a finite global prefix specify each sequence.  Thus at least one
exact infinite transcript $h^\infty$ is an atom under $\Pp$.  Let $E_t$
denote its prefix event, let $E_\infty=\bigcap_tE_t$, and write

\begin{equation}
 \xi:=\Pp(E_\infty)>0,
 \qquad \Pp(E_t)\ge\xi\quad\text{for every }t.
 \label{eq:positive_atom}
\end{equation}

On this positive-probability atom, we can translate the assumed learning
rates into deterministic restrictions on likelihoods along one action path.

\subsection{The transcript carries at least rate \texorpdfstring{$\rho$}{rho}}

Let $H_{i,t}$ be investor $i$'s observed action history immediately before her
date-$t$ signal and position, including her remembered actions.  For every
value $h$ of $H_{i,t}$ with positive probability, define the outside
observer's log likelihood by

\begin{equation}
 Q_{i,t}(h)=\log\frac{\Pp(H_{i,t}=h)}{\Pm(H_{i,t}=h)},
 \label{eq:outside_Q}
\end{equation}

and write $Q_{i,t}=Q_{i,t}(H_{i,t})$ for the corresponding random variable.
A finite action history has positive probability under one state if and
only if it does under the other, so $Q_{i,t}$ is well defined almost surely.
Write $\bar H_{i,t}$ for the value of $H_{i,t}$ that $h^\infty$ prescribes,
namely investor $i$'s own and in-neighbor positions through date $t-1$; it
contains no signals.  Along $h^\infty$ we evaluate $Q_{i,t}$ at
$\bar H_{i,t}$.

The event $A_{i,t}=\{a_{i,t-1}=+1\}$ is measurable with respect to
$H_{i,t}$.  Changing measure, we obtain

\begin{align}
 \Pp\bigl(A_{i,t}\cap\{Q_{i,t}<\rho t\}\bigr)
 &=\int_{A_{i,t}\cap\{Q_{i,t}<\rho t\}}e^{Q_{i,t}}d\Pm
 \nonumber\\
 &\le e^{\rho t}\Pm(A_{i,t})
 \le2e^{\rho t-\rho'(t-1)}.
 \label{eq:outside_change_measure}
\end{align}

The right side is summable.  Since $A_{i,t}$ eventually occurs under the high
state, Borel--Cantelli gives

\begin{equation}
 \liminf_{t\to\infty}\frac{Q_{i,t}}t\ge\rho
 \quad\Pp\text{-almost surely}.
 \label{eq:outside_rate}
\end{equation}

The likelihood in \eqref{eq:outside_Q} depends only on the action transcript.
The selected atom has positive probability and hence cannot lie in the null
exceptional set.  It follows that \eqref{eq:outside_rate} holds along
$h^\infty$ for every investor.

\subsection{Private fibers and social residuals}

Use the independent-seed representation of Section \ref{sec:complete}.  On a
general graph, let $C_{j,t}$ be the set of investor $j$'s signal and seed
prefixes through date $t$ that produce her prescribed action path in
$h^\infty$ when the actions she observes, those of her in-neighbors, follow
their prescribed paths.  Induction over dates shows that the selected global
prefix is realized exactly when every investor's primitives lie in her fiber:
at each date, every investor has so far observed prescribed actions, so her
next action is prescribed as well.  The rectangle identity therefore holds on
every graph:

\begin{equation}
 E_t=\prod_{j=1}^n C_{j,t},
 \qquad
 \mathbb P_\theta(E_t)=\prod_j\mathbb P_\theta(C_{j,t})
 \quad\text{for both states}.
 \label{eq:selected_rectangle}
\end{equation}

Equation \eqref{eq:positive_atom} bounds every high-state factor below:
$\Pp(C_{i,t})\ge\xi$.  Define

\begin{equation}
 b_{i,t}=\log\frac{\Pp(C_{i,t})}{\Pm(C_{i,t})},
 \qquad
 \pi_i=\limsup_{t\to\infty}\frac{b_{i,t}}t.
 \label{eq:pi_i}
\end{equation}

Under the high state, $R_{i,t}/t\to\mu$.  Since

\begin{equation}
 \Pm(C_{i,t})=\Ep\!\left[e^{-R_{i,t}}\ind_{C_{i,t}}\right],
 \label{eq:fiber_change_measure}
\end{equation}

we can combine the uniform lower bound on $\Pp(C_{i,t})$ with the law of
large numbers to obtain

\begin{equation}
 0\le\pi_i\le\mu.
 \label{eq:pi_bounds}
\end{equation}

The local observed history also factors.  Let $F_{i,t}$ be the set of
profiles of the other investors' signal and seed prefixes through date $t-1$
for which, when investor $i$'s actions are frozen at her prescribed path, the
induced action paths of her in-neighbors through date $t-1$ coincide with
$h^\infty$.  Freezing investor $i$'s actions makes the other investors'
actions a function of their own primitives alone, so $F_{i,t}$ is well
defined.  Put $K_{i,\theta,t}:=\mathbb P_\theta(F_{i,t})$.  The same date
induction as for \eqref{eq:selected_rectangle} gives

\begin{equation}
 \{H_{i,t}=\bar H_{i,t}\}=C_{i,t-1}\times F_{i,t},
 \qquad
 \mathbb P_\theta(H_{i,t}=\bar H_{i,t})
 =\mathbb P_\theta(C_{i,t-1})K_{i,\theta,t}.
 \label{eq:local_factorization}
\end{equation}

Indeed, at each date, investor $i$ has so far observed prescribed actions
and plays her prescribed action because her primitives lie in $C_{i,t-1}$,
while the other investors have so far faced her prescribed actions and
therefore move exactly as in the frozen dynamics.  Because $F_{i,t}$
involves only the other investors' primitives, $K_{i,\theta,t}$ does not
depend on investor $i$'s exact primitive within $C_{i,t-1}$.  Put

\begin{equation}
 V_{i,t}=\log\frac{K_{i,+,t}}{K_{i,-,t}},
 \qquad
 \nu_i=\liminf_{t\to\infty}\frac{V_{i,t}}t.
 \label{eq:nu_i}
\end{equation}

Then, at the prescribed local history $\bar H_{i,t}$,

\begin{equation}
 Q_{i,t}=b_{i,t-1}+V_{i,t},
 \qquad
 L_{i,t}=R_{i,t}+V_{i,t}.
 \label{eq:local_decompositions}
\end{equation}

The first identity decomposes the information in the local action history
for an outside observer.  In the second, knowledge of investor $i$'s exact
private history replaces the information in her own action path.  Take a
subsequence along which $V_{i,t}/t$ converges to its liminf.  From
\eqref{eq:outside_rate}, we obtain

\begin{equation}
 \rho\le\pi_i+\nu_i,
 \qquad \nu_i> -\mu.
 \label{eq:rho_pi_nu}
\end{equation}

\subsection{Persistence and conservation}

The selected transcript eventually prescribes plus for every investor.
Under the posterior support band, an investor must choose plus whenever
$R_{i,t}+V_{i,t}>K_\delta$.  Private signal paths that stay above this moving
boundary therefore belong to the selected private fiber.  We use a tilted
random-walk survival estimate to bound their likelihood cost.

\begin{lemma}[Persistence]
\label{lem:persistence}
For every investor on the selected transcript,

\begin{equation}
 \pi_i\le I_p(\nu_i)\quad\text{if }-\mu<\nu_i\le\mu,
 \qquad
 \pi_i=0\quad\text{if }\nu_i\ge\mu.
 \label{eq:persistence}
\end{equation}
\end{lemma}

The lemma also covers negative social slopes.  For any
$a\in(-\mu,\min\{\nu_i,\mu\})$, tilt the future frequency of high signals
under the low state to $(1-a/\ell+\zeta/\ell)/2$.  Under this law, the walk
$R_{i,t}+at$ has positive drift.  Fix $\varepsilon\in(0,\mu+a)$ and start
from the event $Z_S=C_{i,S}\cap\{R_{i,S}\ge(\mu-\varepsilon)S\}$ at a large
date $S$; it has positive $\Pp$-probability because $\Pp(C_{i,S})\ge\xi$
while $\Pp(R_{i,S}<(\mu-\varepsilon)S)\to0$, hence positive
$\Pm$-probability by finite-prefix mutual absolute continuity.  From $Z_S$,
the walk stays above the posterior band for $T$ further dates with a tilted
probability bounded below uniformly in $T$.  The change-of-measure cost
tends to

\[
 D_{\mathrm{Ber}}
 \left(\frac{1-a/\ell}{2}\middle\|q\right)=I_p(a).
\]

Along every such continuation, the investor must keep choosing plus; hence
the continuation remains in $C_{i,S+T}$, and
$\Pm(C_{i,S+T})\ge\Pm(Z_S)\,\Pm(G_T)$ for the survival event $G_T$ of
Lemma \ref{lem:tilted_survival}.  Since $b_{i,t}\le-\log\Pm(C_{i,t})$,
dividing by $S+T$, letting $T\to\infty$, and then letting
$\varepsilon,\zeta\downarrow0$ and $a\uparrow\min\{\nu_i,\mu\}$ gives
\eqref{eq:persistence}.  We state and prove the finite-horizon survival bound
and complete this deduction in Appendix \ref{app:tilted_survival}.

For the second restriction, we bound the social evidence using the other
investors' private fibers.  Let

\begin{equation}
 \Lambda=\sum_{j=1}^n\pi_j.
 \label{eq:slope_total}
\end{equation}

Since $K_{i,\theta,t}=\mathbb P_\theta(F_{i,t})$ is a probability,
$K_{i,+,t}\le1$.  Moreover
$F_{i,t}\supseteq\prod_{j\ne i}C_{j,t-1}$: if every other investor's
primitives lie in her fiber, then, with investor $i$ frozen at her prescribed
path, the date induction behind \eqref{eq:selected_rectangle} makes every
investor play her prescribed action, so in particular investor $i$'s
in-neighbors do.  Hence

\begin{equation}
 K_{i,-,t}\ge\prod_{j\ne i}\Pm(C_{j,t-1}),
 \qquad K_{i,+,t}\le1.
 \label{eq:kernel_conservation}
\end{equation}

Because $\Pp(C_{j,t})\ge\xi$,

\begin{equation}
 -\log\Pm(C_{j,t})
 =b_{j,t}-\log\Pp(C_{j,t})
 \le b_{j,t}-\log\xi.
 \label{eq:minus_fiber_cost}
\end{equation}

Passing to limits in \eqref{eq:kernel_conservation}, we obtain

\begin{equation}
 \nu_i\le\Lambda-\pi_i,
 \qquad
 \rho\le\pi_i+\nu_i\le\Lambda.
 \label{eq:conservation}
\end{equation}

Thus an investor's linear social evidence is bounded above by the total
wrong-state likelihood cost of the other investors' selected private fibers.

\subsection{The scalar contradiction}

Extend $I_p$ to the right by

\begin{equation}
 \bar I_p(x)=
 \begin{cases}
 I_p(x),&x\le\mu,\\
 0,&x\ge\mu,
 \end{cases}
 \qquad x> -\mu,
 \label{eq:Ibar}
\end{equation}

and put $g(x)=x+\bar I_p(x)$.  The function $g$ is continuous and strictly
increasing on $(-\mu,\infty)$: on $(-\mu,0]$ it equals $I_p(-x)$ by
\eqref{eq:binary_identity}, which increases in $x$ because $I_p$ is strictly
decreasing on $[0,\mu]$; on $[0,\mu]$ its derivative $1+I_p'$ is at least
$1/2$ by \eqref{eq:IA_rate_derivatives} and the discussion following it in
Appendix \ref{app:rate_details}; and beyond $\mu$ it is the identity.
Combining \eqref{eq:rho_pi_nu} with
\eqref{eq:persistence} gives

\begin{equation}
 \rho\le g(\nu_i).
 \label{eq:g_bound}
\end{equation}

Since $C_p=g(0)<\rho<\mu$, by \eqref{eq:rho_choice} and $\Gamma_n>C_p$, there
is a unique
$a_0\in(0,\mu)$ such that

\begin{equation}
 g(a_0)=a_0+I_p(a_0)=\rho.
 \label{eq:a0_def}
\end{equation}

By monotonicity, $\nu_i\ge a_0$.  Persistence then implies
$\pi_i\le I_p(a_0)$, and so

\begin{equation}
 \Lambda\le nI_p(a_0).
 \label{eq:slope_upper}
\end{equation}

Combining \eqref{eq:conservation}, \eqref{eq:a0_def}, and
\eqref{eq:slope_upper},

\begin{equation}
 a_0+I_p(a_0)=\rho\le\Lambda\le nI_p(a_0),
\end{equation}

which implies $a_0\le(n-1)I_p(a_0)$.  Since
$(n-1)I_p(x)-x$ is strictly decreasing and equals zero at $\beta_n$, we have
$a_0\le\beta_n$.  Applying the increasing function $g$ gives

\begin{equation}
 \rho=g(a_0)\le g(\beta_n)=\Gamma_n,
\end{equation}

in contradiction with \eqref{eq:rho_choice}.  This proves Proposition
\ref{prop:universal_cap}.

\subsection{Existence and exact equality}

Every finite disclosure graph has an infinite-horizon sequential equilibrium.
To establish existence, we start with finite-horizon sequential equilibria
and use compactness of the countable product of behavioral and belief
coordinates.  One global diagonal sequence of completely mixed assessments
establishes consistency; uniform continuity at the discounted tail gives
sequential rationality.  Appendix \ref{app:existence} contains the proof.

Take any sequential equilibrium on the complete graph.  By Section
\ref{sec:complete}, every investor has a rate of at least $\Gamma_n$.
Proposition \ref{prop:universal_cap} bounds at least one of these rates above
by $\Gamma_n$.  The public/action sandwich
\eqref{eq:public_action_sandwich} equates every complete-network investor's
rate with the public-risk rate, so all these rates equal $\Gamma_n$.  The
complete graph is strongly connected and therefore attains the lower bound
in \eqref{eq:Rn_def}.  The proposition gives the reverse bound, which proves
\eqref{eq:main_theorem} for every $n\ge2$.

Two further assertions of Theorem \ref{thm:main} remain.  For $n=1$, the
only graph is the single node, which is trivially strongly connected, and a
sequential equilibrium exists by Appendix \ref{app:existence}.  A lone
investor's actions never affect her future signals, and her consistent
belief at every information set equals the posterior given her signals,
since her own actions are independent of the state given those signals.
Hence the optimal continuation value from date $t+1$ onward depends only on
her signals and is the same after either current action; by sequential
rationality her equilibrium continuation attains it, so a current deviation
to the posterior-nonmodal action strictly lowers her expected payoff
whenever her posterior differs from $1/2$.  Every supported action is
therefore posterior-modal in that case, and patience cannot help.  On a tie, the signal path is
equally likely under both states, so the tie action contributes half the tie
probability to the error whatever it is; by state symmetry her date-$t$
error therefore equals the isolated Bayes error of
\eqref{eq:IA_autarky_error} under every tie rule, and its exponent is $C_p$
by \eqref{eq:IA_autarky_ld}.  This
gives \eqref{eq:n1_value}.  Finally, $R_n=\Gamma_n$ for every $n\ge2$ and
Proposition \ref{prop:properties}(ii) give
$R_\infty=\limsup_nR_n=\lim_n\Gamma_n=\mu$, which is
\eqref{eq:large_n_value}.  This completes the proof of Theorem
\ref{thm:main}.

\subsection{The persistent-consensus exponent}

Apart from its final step, the argument of this section used $\rho>\Gamma_n$
only through the weaker bound $\rho>C_p$.  Run on the complete network,
where every rate equals
$\Gamma_n$, it instead identifies the exponent of a persistent wrong
consensus.

\begin{corollary}[Persistent wrong consensus attains the frontier]
\label{cor:persistent_consensus}
Let $n\ge2$ and fix any sequential equilibrium on the complete disclosure
network.  Let $h^\infty$ be any action transcript that is unanimous plus
after some finite date and has $\Pp(E_\infty)>0$, where $E_t$ denotes its
date-$t$ prefix event and $E_\infty=\bigcap_tE_t$ is the event that
$h^\infty$ occurs; such transcripts exist.  Then

\begin{equation}
 \lim_{t\to\infty}-\frac1t\log\Pm(E_t)=\Gamma_n.
 \label{eq:persistent_consensus_exponent}
\end{equation}

Under the low state, $E_t$ is a persistent wrong consensus following a finite
initial segment, and its exponent equals that of the entire mistake event
$\{a_{i,t}\ne\theta\}$ of every investor $i$.
\end{corollary}

\begin{proof}
By Theorem \ref{thm:main}, $r_i=\Gamma_n>0$ for every investor, so
\eqref{eq:summable_errors} holds with $\rho'$ replaced by any fixed
$\rho_0'\in(0,\Gamma_n)$, and the
Borel--Cantelli and countability argument leading to
\eqref{eq:positive_atom} supplies at least one transcript of the required
kind.  Now fix any such $h^\infty$, let $S_0$ be a date after which it
prescribes plus to every investor, and put $\xi=\Pp(E_\infty)>0$, so that
$\Pp(E_t)\ge\xi$ for every $t$.  For $t>S_0$ and any fixed investor $i$,
$E_t\subseteq\{a_{i,t}=+1\}$, so $\Pm(E_t)\le2\Err_{i,t}$ and

\[
 \liminf_{t\to\infty}-\frac1t\log\Pm(E_t)\ge r_i=\Gamma_n.
\]

For the reverse inequality, fix $\rho\in(C_p,\Gamma_n)$ and choose
$\rho'\in(\rho,\Gamma_n)$.  Then \eqref{eq:summable_errors} holds, and the
arguments from \eqref{eq:outside_Q} through \eqref{eq:slope_upper} apply along
the fixed $h^\infty$: they use $\rho<\rho'$, \eqref{eq:summable_errors}, and
$C_p<\rho<\mu$ in the definition \eqref{eq:a0_def} of $a_0$, but not
$\rho>\Gamma_n$, and for each such $\rho$ the almost-sure statement
\eqref{eq:outside_rate} holds on the positive-probability atom.  They give
$\nu_i\ge a_0$ and $\pi_i\le I_p(a_0)$ for every $i$, where $g(a_0)=\rho$,
so $\Lambda\le nI_p(a_0)$.  Here $\pi_i$, $\nu_i$, and $\Lambda$ depend only on
$h^\infty$, not on $\rho$.  By \eqref{eq:selected_rectangle} and
\eqref{eq:minus_fiber_cost},

\[
 -\frac1t\log\Pm(E_t)
 =\sum_{j=1}^n\frac{-\log\Pm(C_{j,t})}{t}
 \le\sum_{j=1}^n\frac{b_{j,t}}t-\frac{n\log\xi}t,
\]

whose limsup is at most $\Lambda\le nI_p(a_0)$.  As $\rho\uparrow\Gamma_n$,
continuity and strict monotonicity of $g$ give $a_0\uparrow\beta_n$, so
$nI_p(a_0)\to nI_p(\beta_n)=\Gamma_n$.  This proves
\eqref{eq:persistent_consensus_exponent}.  Letting $\rho\uparrow\Gamma_n$
in $\pi_j\le I_p(a_0)$, $\nu_j\ge a_0$, and $\Lambda\le nI_p(a_0)$ gives
$\pi_j\le I_p(\beta_n)$, $\nu_j\ge\beta_n$, and $\Lambda\le\Gamma_n$, while
the two displays give $\Lambda\ge\Gamma_n$.  Hence $\Lambda=\Gamma_n$,
$\pi_j=I_p(\beta_n)=\Gamma_n/n$ for every $j$, and by
\eqref{eq:conservation} $\nu_j\le\Lambda-\pi_j=\beta_n$, so $\nu_j=\beta_n$
for every investor.  These are the private and social slopes of the
heuristic in the introduction.
\end{proof}

Exchanging the roles of the two states gives the symmetric statement: the
relabeling $\theta\mapsto-\theta$, $s\mapsto-s$, $a\mapsto-a$ maps any
sequential equilibrium $\sigma$ to a sequential equilibrium $\sigma'$ and
the law under $(\sigma,+)$ to the law under $(\sigma',-)$.  Applied to
$\sigma'$ and $-h^\infty$, the corollary gives
$\lim_{t\to\infty}-\frac1t\log\Pp(E_t)=\Gamma_n$ for every transcript
$h^\infty$ that is eventually unanimous minus and has $\Pm(E_\infty)>0$.

\section{Implications and Scope}
\label{sec:implications}

Even two investors learn faster in equilibrium by observing each other
than by relying on their own research alone. Complete observation gives
the largest possible learning rate to the slowest investor in a group of
any size. That gain has a limit: the equilibrium rate remains bounded as
the group grows, while the rate from pooling private signals grows in
proportion to the number of investors.

This rate guarantee requires no equilibrium selection. It does not imply
that additional links improve every intermediate network, that errors are
lower at every date, or that complete disclosure maximizes discounted
welfare. Patience can change experimentation and finite-time accuracy
without changing the exponent.

The long/short interpretation describes directional decisions, not asset
pricing. There are no prices, market clearing, wealth constraints, risk
aversion, or trading feedback. The theorem consequently makes no claim
about returns, volatility, bubbles, or price discovery. Informational
prices provide a different channel for learning
\citep{Grossman1976,GrossmanStiglitz1980,Vives1993}.

The exact frontier in Theorem~\ref{thm:main} uses symmetric binary signals.
The strict gain in Theorem~\ref{thm:asymmetric} does not. The result
concerns repeated Bayesian decisions and an asymptotic exponent; it does
not determine the finite-sample accuracy of an aggregate forecast, as
studied by \citet{DaHuang2020}.

\subsection*{Future work}
Theorem~\ref{thm:asymmetric} leaves the exact asymmetric rate open. Does the
frontier equal the slower of the rates associated with persistent wrong consensus
in the two states?

\section*{Research Materials}
\label{sec:research-materials}

The supplement contains
the code for Table~\ref{tab:numerical_rates} and Lean~4 proofs for the
symmetric and asymmetric models. For Theorem~\ref{thm:asymmetric}, it proves
equilibrium existence and the bound on each investor's error exponent
directly from the finite-signal game.

\begingroup
\small
\onehalfspacing
\setlength{\bibsep}{4pt}

\endgroup

\clearpage
\appendix
\section*{Appendix}
\begin{center}
{\Large Faster than Autarky}
\end{center}

\vspace{2em}
\noindent This appendix gives the large-deviation calculations, proves the
strict gap for nonunanimous action profiles, and supplies the regular-node
bounds and survival argument used in the main proofs.  It also establishes
sequential-equilibrium existence in the infinite-horizon game.  Notation is
the same as in the article.

\setcounter{section}{0}
\renewcommand{\thesection}{IA.\arabic{section}}
\renewcommand{\thesubsection}{IA.\arabic{section}.\arabic{subsection}}

\section{Rate-Function Details}
\label{app:rate_details}

\subsection{Autarky}

Under the high state, let $K_t\sim\operatorname{Binomial}(t,p)$ denote the number of
positive signals.  With fair treatment of exact posterior ties, the isolated
Bayes error is

\begin{equation}
 A_t=\Pr_p(K_t<t/2)+\frac12\Pr_p(K_t=t/2).
 \label{eq:IA_autarky_error}
\end{equation}

Cramer's theorem gives the exponential rate; the same rate follows from the
elementary binomial tail ratio:

\begin{equation}
 A_t=\exp\{-tD_{\mathrm{Ber}}(1/2\|p)+o(t)\}.
 \label{eq:IA_autarky_ld}
\end{equation}

Since

\begin{equation}
 D_{\mathrm{Ber}}(1/2\|p)
 =-\frac12\log(4p(1-p))
 =-\log(2\sqrt{p(1-p)}),
\end{equation}

the autarky rate is $C_p$.

\subsection{The binary likelihood identity}

For $x\in[-\mu,\mu]$, put $u_x=(1+x/\ell)/2$.  Since $q=1-p$,

\begin{align}
 I_p(-x)-I_p(x)
 &=D_{\mathrm{Ber}}(1-u_x\|p)-D_{\mathrm{Ber}}(u_x\|p)
 \nonumber\\
 &=x.
 \label{eq:IA_binary_identity}
\end{align}

Thus $I_p(-x)=x+I_p(x)$.  Differentiating $D_{\mathrm{Ber}}(u_x\|p)$ in $x$
with $du_x/dx=1/(2\ell)$ gives

\begin{equation}
 I_p'(x)=\frac1{2\ell}\log\frac{u_x(1-p)}{(1-u_x)p},
 \qquad
 I_p''(x)=\frac1{4\ell^2u_x(1-u_x)}>0.
 \label{eq:IA_rate_derivatives}
\end{equation}

Hence on $[0,\mu]$, $I_p$ is strictly convex and strictly decreasing, with
$I_p(0)=C_p$, $I_p(\mu)=0$, $I_p'(0)=-1/2$, and $I_p'(\mu)=0$, since
$u_0=1/2$ and $u_\mu=p$.  As $I_p'$ increases from $-1/2$ to $0$ on
$[0,\mu]$, the function $x+I_p(x)$ has derivative at least $1/2$ there and
is strictly increasing.

\subsection{Fixed point and large-population expansion}

For $n\ge2$, the function $f_n(x)=(n-1)I_p(x)-x$ decreases strictly from
$(n-1)C_p$ to $-\mu$ on $[0,\mu]$.  Its unique zero is $\beta_n$.
The zero increases strictly with $n$, because $f_{n+1}-f_n=I_p>0$ on
$[0,\mu)$.  The identity $I_p(\beta_n)=\beta_n/(n-1)$ then implies that the
roots converge to $\mu$.

Let $v=4pq\ell^2$, the high-state variance of one likelihood increment.
Since $I_p(\mu)=I_p'(\mu)=0$ and, by \eqref{eq:IA_rate_derivatives},
$I_p''(\mu)=1/(4\ell^2pq)=1/v$, Taylor's theorem gives

\begin{equation}
 I_p(\mu-y)=\frac{y^2}{2v}+O(y^3).
 \label{eq:IA_rate_expansion}
\end{equation}

Substituting this expansion into the fixed-point equation yields

\begin{equation}
 \mu-\beta_n=\sqrt{\frac{2v\mu}{n}}+O(n^{-1}),
 \qquad
 \Gamma_n=\mu-\sqrt{\frac{2v\mu}{n}}+O(n^{-1}).
 \label{eq:IA_gamma_expansion}
\end{equation}

\section{The Strict Mixed-Profile Gap}
\label{app:mixed_gap}

Recall

\begin{equation}
 c(\lambda)=-\log\left(
 p^{1-\lambda}q^\lambda+q^{1-\lambda}p^\lambda
 \right).
 \label{eq:IA_c_def}
\end{equation}

This function is symmetric around $1/2$, strictly concave on $(0,1)$, increasing on
$[0,1/2]$, and $c(1/2)=C_p$.  Cramer's dual relation is

\begin{equation}
 I_p(\beta)=\sup_{\lambda\in[0,1]}
 \{c(\lambda)-\lambda\beta\}.
 \label{eq:IA_dual}
\end{equation}

For $n\ge2$, consider

\[
 J(\lambda)=\frac{nc(\lambda)}{1+(n-1)\lambda},
 \qquad\lambda\in[0,1].
\]

Since $c(0)=c(1)=0$ and $c>0$ on $(0,1)$, $J$ vanishes at both endpoints and
is positive inside, so its supremum is attained at an interior point
$\lambda_*$ with $J'(\lambda_*)=0$.  The sign of $J'$ is that of
$\Phi(\lambda)=c'(\lambda)(1+(n-1)\lambda)-(n-1)c(\lambda)$.  With
$M(\lambda)$ as in \eqref{eq:chernoff_c}, which equals
$pe^{-\lambda\ell}+qe^{\lambda\ell}$ because $\ell=\log(p/q)$, direct
differentiation gives
$c'(\lambda)=\ell\,(pe^{-\lambda\ell}-qe^{\lambda\ell})/M(\lambda)$ and
$c''(\lambda)=-4\ell^2pq/M(\lambda)^2<0$, so $c'(0)=\mu$, $c'(1/2)=0$,
$c'(1)=-\mu$, and $c'$ decreases strictly from $\mu$ to $-\mu$ on $[0,1]$.
Thus $\Phi(0)=\mu>0$ and $\Phi(1/2)=-(n-1)C_p<0$, while
$\Phi'(\lambda)=c''(\lambda)(1+(n-1)\lambda)<0$.  The first-order condition
therefore has a unique root in $[0,1]$, which lies in $(0,1/2)$; hence that
root is $\lambda_*$, and $J$ attains its supremum there.  Put $\beta=c'(\lambda_*)\in(0,\mu)$.  The supremum in
\eqref{eq:IA_dual} is attained where $c'(\lambda)=\beta$, that is, at
$\lambda_*$, so $c(\lambda_*)=I_p(\beta)+\lambda_*\beta$.  Substituting into
$\Phi(\lambda_*)=0$ yields $\beta=(n-1)I_p(\beta)$, so $\beta=\beta_n$, and
then $J(\lambda_*)=n\beta_n/(n-1)=\Gamma_n$.

Here a mixed profile means a nonunanimous action profile, not a behavioral
mixed strategy.  For $n=2$, such a profile permits $\lambda=1/2$, giving a
regular-overlap rate of $2C_p$.  Since $\beta_2>0$ and $I_p$ is strictly decreasing,

\begin{equation}
 \Gamma_2=2I_p(\beta_2)<2C_p.
 \label{eq:IA_gamma2_gap}
\end{equation}

For $n\ge3$, put $\lambda_0=1/(n-1)\le1/2$.  We show

\begin{equation}
 nc(\lambda_0)>\Gamma_n.
 \label{eq:IA_mixed_strict}
\end{equation}

If $\lambda_*\le\lambda_0$, monotonicity of $c$ gives

\[
 c(\lambda_0)\ge c(\lambda_*)
 >\frac{c(\lambda_*)}{1+(n-1)\lambda_*}.
\]

If $\lambda_*>\lambda_0$, concavity and $c(0)=0$ give

\[
 c(\lambda_0)
 \ge\frac{\lambda_0}{\lambda_*}c(\lambda_*)
 =\frac{c(\lambda_*)}{(n-1)\lambda_*}
 >\frac{c(\lambda_*)}{1+(n-1)\lambda_*}.
\]

Multiplication by $n$ proves \eqref{eq:IA_mixed_strict}.  Each interval in
\eqref{eq:mixed_parameters} contains $\lambda_0$, its reflection, or a point
closer to $1/2$.  The same lower rate therefore applies to every nonunanimous
profile.  In the notation of \eqref{eq:mixed_gap},
$\rho_2^{\mathrm{mix}}=2c(1/2)=2C_p$ and $\rho_n^{\mathrm{mix}}=nc(\lambda_0)$
for $n\ge3$, so \eqref{eq:IA_gamma2_gap} and \eqref{eq:IA_mixed_strict} give
$\rho_n^{\mathrm{mix}}>\Gamma_n$ for every $n\ge2$, as used in
\eqref{eq:switching_bound} and \eqref{eq:IA_full_suffix}.

\section{Regular-Node Renyi Bounds and the Suffix Scan}
\label{app:regular_details}

The switching proof depends on restricting the sums to regular nodes.
Fix a terminal date $t$ and $\eta>0$, and define

\begin{equation}
 \mathcal R_s(t,\eta)
 =\{h^s:\max_i|B_i^s(h)-B_i^{s-1}(h)|\le\eta t\}.
\end{equation}

Let $\mathcal R_s^a(t,\eta)$ be the subset with current profile $a$.
The sums below remain restricted to regular nodes until a bounding partition
sum is explicitly extended to all histories.

At a regular node, the posterior support band gives

\begin{align}
 a_i=-1&\Rightarrow
 x_i\le
 e^{\lambda(H_t-\sum_{j\ne i}B_j^s)}A_i^\lambda,
 \label{eq:IA_minus_fiber}\\
 a_i=+1&\Rightarrow
 y_i\le
 e^{(1-\lambda)(H_t+\sum_{j\ne i}B_j^s)}A_i^\lambda,
 \label{eq:IA_plus_fiber}
\end{align}

where $H_t$ is as in \eqref{eq:Ht}, with $K$ in place of $K_\delta$ under the
hypothesis of Proposition \ref{prop:public_lower}.  If all actions are minus,
multiplication gives

\begin{equation}
 p_h^{D_\lambda}
 \le e^{n\lambda H_t}A_h^\lambda
 q_h^{(n-1)\lambda},
 \qquad D_\lambda=1+(n-1)\lambda.
 \label{eq:IA_all_minus_node}
\end{equation}

Taking $D_\lambda$-th roots and applying H\"older over
$\mathcal R_s^{(-,\ldots,-)}(t,\eta)$,

\begin{align}
 \sum_{h\in\mathcal R_s^{(-,\ldots,-)}}p_h
 &\le e^{n\lambda H_t/D_\lambda}
 \left(\sum_hA_h^\lambda\right)^{1/D_\lambda}
 \left(\sum_hq_h\right)^{(n-1)\lambda/D_\lambda}
 \nonumber\\
 &\le
 \exp\left\{\frac{n\lambda H_t-nc(\lambda)s}{D_\lambda}\right\}.
 \label{eq:IA_holder}
\end{align}

The full partition sum enters only in the last line.  The left-hand side
still sums over regular nodes.  Reflecting states and signs gives the
all-plus bound.

For a nonunanimous profile, let $M$ be the minus set, $P$ the plus set,
$m=|M|$, and $r=|P|$.  Multiplying
\eqref{eq:IA_minus_fiber} over $M$ and
\eqref{eq:IA_plus_fiber} over $P$ gives a social-likelihood coefficient

\[
 \alpha B_M+(\alpha-1)B_P,
 \qquad \alpha=r-(n-1)\lambda.
\]

The primitive-mass side is $q_he^{B_M}$.  Multiplying by $e^{B_P}$ yields

\begin{equation}
 p_h^{1-\alpha}q_h^\alpha
 \le e^{kH_t}A_h^\lambda,
 \qquad k=\lambda m+(1-\lambda)r.
 \label{eq:IA_mixed_cancel}
\end{equation}

For $\lambda$ in \eqref{eq:mixed_parameters}, $\alpha\in[0,1]$ and
$\min(p_h,q_h)\le p_h^{1-\alpha}q_h^\alpha$.  Summation over
$\mathcal R_s^a(t,\eta)$ and the partition identity gives
\eqref{eq:mixed_regular_sum}.

We now give the suffix calculation with its finite factors intact.  If
every one of the last $L$ transitions is singular, fiber nesting and
$|\Delta B_i|\le\Delta U_i+\Delta W_i$ yield

\[
 \min(p_h,q_h)\le e^{-L\eta t/2}.
\]

There are at most $2^{nt}$ terminal transcripts.  Every remaining terminal
cell has a regular ancestor among the last $L$ dates.  Overlap monotonicity
bounds the total contribution of its descendants by that ancestor's overlap.
Summing over $L$ dates and $2^n$ profiles gives

\begin{align}
 O_t
 &\le L2^n e^{-\Gamma_nt+A_n\eta t+O(1)}
 +L2^n e^{-\rho_n^{\mathrm{mix}}t+A_n'\eta t+O(1)}
 \nonumber\\
 &\quad+e^{-(L\eta/2-n\log2)t}.
 \label{eq:IA_full_suffix}
\end{align}

After fixing $\eta$, choose $L$ so that the last exponent exceeds
$\Gamma_n+1$.  Keep this suffix length fixed as $t\to\infty$, and then take
$\eta\downarrow0$.

\section{Tilted Survival for Slopes of Either Sign}
\label{app:tilted_survival}

Under $\Pm$, let $X_1,X_2,\ldots$ be iid raw likelihood increments taking
$+\ell$ with probability $q$ and $-\ell$ with probability $p$.  Their mean
is $-\mu$.

\begin{lemma}[Finite-horizon tilted survival]
\label{lem:tilted_survival}
Fix $a\in(-\mu,\mu)$.  For small $\zeta>0$, define a tilted law
$\widetilde{\mathbb P}_{a,\zeta}$ by

\begin{equation}
 \widetilde{\mathbb P}_{a,\zeta}(X=+\ell)
 =u_{a,\zeta}
 =\frac{1-a/\ell+\zeta/\ell}{2}.
 \label{eq:IA_tilt}
\end{equation}

Then $\widetilde{\mathbb E}[X+a]=\zeta$ and

\begin{equation}
 d_{a,\zeta}:=
 D(\widetilde{\mathbb P}_{a,\zeta}\|\Pm)
 \longrightarrow I_p(a)
 \quad\text{as }\zeta\downarrow0.
 \label{eq:IA_tilt_cost}
\end{equation}

There are a buffer $\bar b>0$ and a constant $\kappa>0$, both independent of
$T$ and $\varepsilon$, with the following property: for every
$\varepsilon>0$ there is a horizon $T_\varepsilon$ such that for every
$T\ge T_\varepsilon$ there is an event $G_T=G_T^\varepsilon$, determined by
$(X_1,\ldots,X_T)$, such that

\begin{align}
 G_T&\subseteq
 \left\{\bar b+\sum_{r=1}^k(X_r+a)>0
       \text{ for every }1\le k\le T\right\},
 \label{eq:IA_survival_event}\\
 \Pm(G_T)&\ge\frac\kappa2
 e^{-(d_{a,\zeta}+\varepsilon)T}.
 \label{eq:IA_survival_bound}
\end{align}
\end{lemma}

\begin{proof}
The mean follows from \eqref{eq:IA_tilt}; direct calculation gives
\eqref{eq:IA_tilt_cost}.  Under the tilted law, $X+a$ is bounded and has
positive mean.  For some $\gamma>0$,
$\widetilde{\mathbb E}[e^{-\gamma(X+a)}]<1$.  The exponential
supermartingale ruin bound bounds the probability of ever crossing zero from
buffer $\bar b$ by $e^{-\gamma\bar b}$.  Fix $\kappa\in(0,1)$ and choose
$\bar b>0$ with $e^{-\gamma\bar b}\le1-\kappa$; then survival has probability
at least $\kappa$, uniformly over the horizon.

Now fix $\varepsilon>0$.  Under the tilted law, the terminal log density
relative to $\Pm$, divided by $T$, converges almost surely to $d_{a,\zeta}$.
Let $G_T^\varepsilon$ be the intersection of survival through $T$ with the
event that this log density is no larger than $(d_{a,\zeta}+\varepsilon)T$;
both events are determined by $(X_1,\ldots,X_T)$.  Survival through $T$ has
tilted probability at least $\kappa$ for every $T$, and the density event has
tilted probability tending to one, so there is $T_\varepsilon$ such that the
intersection has tilted probability at least $\kappa/2$ for all
$T\ge T_\varepsilon$.  On that intersection, the reverse density is at least
$e^{-(d_{a,\zeta}+\varepsilon)T}$.  This proves
\eqref{eq:IA_survival_bound}; only $T_\varepsilon$ and $G_T^\varepsilon$
depend on $\varepsilon$.
\end{proof}

The condition $a>-\mu$ is the only sign restriction.  The lemma therefore
covers the negative social slopes used in the universal converse.

\begin{proof}[Proof of Lemma \ref{lem:persistence}]
Fix $a\in(-\mu,\min\{\nu_i,\mu\})$, a small $\zeta>0$, and
$\varepsilon\in(0,\mu+a)$, so that $\mu-\varepsilon+a>0$, and let $\bar b$,
$\kappa$, and $T_\varepsilon$ be as in Lemma \ref{lem:tilted_survival}.  Let
$S_0$ be a date after which $h^\infty$ prescribes plus to investor $i$, and
let $S_1$ be a date after which $V_{i,s}\ge as$; the latter exists because
$\nu_i>a$.  A fixed prefix of investor $i$'s primitives has probability zero
when seeds are continuous, so we start instead from the event

\[
 Z_S=C_{i,S}\cap\{R_{i,S}\ge(\mu-\varepsilon)S\},
\]

with $S\ge\max\{S_0,S_1\}$ chosen so large that
$(\mu-\varepsilon+a)S\ge K_\delta+\bar b$ and
$\Pp(R_{i,S}<(\mu-\varepsilon)S)<\xi$.  Since $\Pp(C_{i,S})\ge\xi$ by
\eqref{eq:positive_atom} and \eqref{eq:selected_rectangle}, we have
$\Pp(Z_S)\ge\xi-\Pp(R_{i,S}<(\mu-\varepsilon)S)>0$, and finite-prefix mutual
absolute continuity gives $\Pm(Z_S)>0$.  Apply Lemma
\ref{lem:tilted_survival} to the increments
$X_r=R_{i,S+r}-R_{i,S+r-1}$, $1\le r\le T$, which under $\Pm$ are iid with
the stated law and independent of the primitives through date $S$, and let
$G_T$ be the resulting event for $T\ge T_\varepsilon$.  On $Z_S\cap G_T$, by
\eqref{eq:IA_survival_event}, for every $1\le k\le T$,

\[
 R_{i,S+k}+a(S+k)
 \ge(\mu-\varepsilon)S+\sum_{r=1}^kX_r+a(S+k)
 >(\mu-\varepsilon+a)S-\bar b\ge K_\delta.
\]

We now argue inductively in $k$.  If investor $i$'s primitives through date
$S+k-1$ lie in $C_{i,S+k-1}$, which holds for $k=1$ because
$Z_S\subseteq C_{i,S}$, then, when her in-neighbors follow their prescribed
paths, her observed history $H_{i,S+k}$ equals $\bar H_{i,S+k}$, so
\eqref{eq:local_decompositions} gives
$L_{i,S+k}=R_{i,S+k}+V_{i,S+k}\ge R_{i,S+k}+a(S+k)>K_\delta$, using
$S+k>S_1$.  By Lemma \ref{lem:posterior_band}, plus is then uniquely forced
at date $S+k$; it is also the prescribed action because $S+k>S_0$; and the
seed at that date is unrestricted.  Hence her primitives through date $S+k$
lie in $C_{i,S+k}$, which completes the induction and shows
$Z_S\cap G_T\subseteq C_{i,S+T}$, with the seeds of dates $S+1,\ldots,S+T$
free.  Independence under $\Pm$ gives

\[
 \Pm(C_{i,S+T})\ge\Pm(Z_S)\,\Pm(G_T)
 \ge\Pm(Z_S)\,\frac\kappa2\,e^{-(d_{a,\zeta}+\varepsilon)T}.
\]

Since $\Pp(C_{i,t})\le1$, we have $b_{i,t}\le-\log\Pm(C_{i,t})$ for every
$t$.  Therefore, for $T\ge T_\varepsilon$,

\[
 \frac{b_{i,S+T}}{S+T}
 \le\frac{-\log\Pm(Z_S)-\log(\kappa/2)+(d_{a,\zeta}+\varepsilon)T}{S+T},
\]

and letting $T\to\infty$ with $S$ fixed gives
$\pi_i\le d_{a,\zeta}+\varepsilon$.  Now let $\varepsilon,\zeta\downarrow0$,
using \eqref{eq:IA_tilt_cost}, and then $a\uparrow\min\{\nu_i,\mu\}$, using
continuity of $I_p$: $\pi_i\le I_p(\min\{\nu_i,\mu\})$.  If $\nu_i\le\mu$,
this is the first case of \eqref{eq:persistence}; if $\nu_i\ge\mu$, then
$I_p(\mu)=0$ and $\pi_i\ge0$ by \eqref{eq:pi_bounds} give $\pi_i=0$, the
second case.
\end{proof}

\section{Infinite-Horizon Sequential-Equilibrium Existence}
\label{app:existence}

\begin{proposition}
Every finite disclosure graph in the model has a sequential equilibrium in
the infinite discounted game.
\end{proposition}

\begin{proof}
For each horizon $T$, truncate the game at date $T$: play stops after the
date-$T$ positions, and payoffs are the normalized discounted flows through
date $T$.  This is a finite game with perfect recall, so it has a sequential
equilibrium assessment $(\sigma^T,\psi^T)$ by \citet{KrepsWilson1982}.
Behavior and belief coordinates are indexed by the countably many finite
information sets, and each lies in a finite-dimensional simplex, so their
product is compact and metrizable.  Extend the finite assessments
arbitrarily after $T$ and extract a coordinatewise convergent subsequence
$T_k$, with limit $(\sigma,\psi)$.

To establish consistency, we construct one global sequence of completely
mixed assessments.  Fix a date $\tau$ and consider the game truncated at
$\tau$.  For every $k$ with $T_k\ge\tau$, the restriction of
$(\sigma^{T_k},\psi^{T_k})$ to information sets at dates through $\tau$ is a
consistent assessment of that finite game, because Bayes beliefs at dates
through $\tau$ depend only on behavior at those dates.  The set of
consistent assessments of a finite game is closed, and restriction is
continuous, so the restriction of $(\sigma,\psi)$ to dates through $\tau$ is
consistent for the game truncated at $\tau$.  Choose a completely mixed
behavior profile on dates through $\tau$ whose Bayes assessment is within
$1/\tau$ of that restriction in every coordinate.  Extend it after date
$\tau$ by arbitrary full-support behavior and compute Bayes beliefs at every
finite information set.  Later behavior does not change earlier Bayes
beliefs, and every coordinate lies at some finite date, so as
$\tau\to\infty$ the resulting globally completely mixed assessments converge
coordinatewise to $(\sigma,\psi)$.

To establish sequential rationality, suppose a continuation deviation at a
fixed finite information set improves the limiting continuation payoff by
$\varepsilon>0$.  Flows are indicators by \eqref{eq:flow_payoff}, so every
normalized continuation payoff is a sum of nonnegative terms.  Choose $\bar t$
larger than the date of that information set and so large that the flows
after date $\bar t$ contribute less than $\varepsilon/4$ to any continuation
payoff; then any two continuation payoffs differ after date $\bar t$ by less than
$\varepsilon/4$, in the limit game and in every horizon-$T_k$ game with
$T_k\ge \bar t$ alike.  Truncate the deviation at $\bar t$ and then return to the
candidate strategy.  Through date $\bar t$ it coincides with the original
deviation, so, counting only flows through date $\bar t$, it gains more than
$\varepsilon-\varepsilon/4=3\varepsilon/4$ against the limiting assessment.
This through-$\bar t$ comparison depends continuously on finitely many strategy
and belief coordinates, so for all large $k$ with $T_k\ge \bar t$ the truncated
deviation gains more than $\varepsilon/2$ through date $\bar t$ against
$(\sigma^{T_k},\psi^{T_k})$.  The flows of the horizon-$T_k$ game after date
$\bar t$ change this comparison by less than $\varepsilon/4$.  The truncated
deviation therefore improves the deviator's continuation payoff in the horizon-$T_k$
game by more than $\varepsilon/4>0$, including at an off-path information
set, where the finite game's own belief $\psi^{T_k}$ applies.  This
contradicts sequential rationality of the finite-horizon assessment.  The
limiting assessment is therefore both consistent and sequentially rational.
\end{proof}

\clearpage
\section{Asymmetric Signals}
\label{app:asymmetric}

In the game of Section~\ref{sec:model}, let $\Pr(\theta=+)=\pi\in(0,1)$ and
$s_{i,t}\mid\theta\overset{\rm iid}{\sim}P_\theta$ across $i,t$, with
$|\mathcal X|<\infty$, $P_+\ne P_-$ and $\min_{\theta,x}P_\theta(x)>0$.
The prior and laws are common knowledge. Set $m=\max\{\lambda_*,1-\lambda_*\}$, where
\[
 c(u)=-\log\sum_{x\in\mathcal X}P_+(x)^{1-u}P_-(x)^u,\qquad
 C=c(\lambda_*)=\max_{u\in[0,1]}c(u),\quad \lambda_*\in[0,1].
\]

\begin{theorem}[Faster than autarky without signal symmetry]
\label{thm:asymmetric}
For every $n\ge2$ and $0<\delta<1$, a sequential equilibrium exists on the
complete network. In every such equilibrium, every investor's error exponent satisfies
\[
 r_i(\sigma)\ \ge\ \frac{nC}{1+(n-1)m}\ >\ C .
\]
\end{theorem}

\begin{proof}
Hölder gives concavity of $c$; strict Cauchy--Schwarz gives
$c(1/2)>c(0)=c(1)=0$. Thus $m<1$ and $B:=nC/D(m)>C$, where
$D(u)=1+(n-1)u$. The autarky exponent is $C$ \citep{Chernoff1952};
Appendix~\ref{app:existence} gives existence for finite, full-support signals.

Fix such an equilibrium. For a profile $a$ with $k$ plus actions, put
$H=H_t+|\log(\pi/(1-\pi))|$, with $H_t$ from \eqref{eq:Ht}.
Since $\sum_h A_h^u=e^{-nsc(u)}$ by \eqref{eq:tilted_partition}, the
overlap $\sum_{h\in\mathcal R_s^a(t,\eta)}\min\{p_h,q_h\}$ is at most $e^{nH-s b_k}$, where
\[
 b_0=\frac{nC}{D(\lambda_*)},\qquad
 b_n=\frac{nC}{D(1-\lambda_*)},\qquad
 b_k=n\,c(k/n)\quad(0<k<n).
\]
For $k=0,n$, apply \eqref{eq:minus_renyi}, \eqref{eq:plus_renyi} respectively
at $\lambda_*$ and Hölder as in \eqref{eq:IA_holder}; $b_0,b_n\ge B$.
For $0<k<n$, $u=k/n$ is admissible in \eqref{eq:mixed_regular_sum}.
Concavity and $\min\{u,1-u\}\ge1/n$ give
\[
 b_k\ge nC\min\!\left\{\frac{u}{\lambda_*},\frac{1-u}{1-\lambda_*}\right\}
     \ge C/m>B\qquad (0<k<n).
\]

For fixed $\eta>0$, choose $L\in\mathbb N$ with $L\eta/2-n\log 2>B$. By \eqref{eq:IA_full_suffix},
\[
 O_t\le 2^nL\,e^{nH-B(t-L+1)}+e^{-(L\eta/2-n\log 2)t}\qquad(t\ge L).
\]
Let $t\to\infty$, then $\eta\downarrow0$; \eqref{eq:public_action_sandwich} gives
$r_i(\sigma)\ge B$ (fixed prior factors).
\end{proof}

\end{document}